\documentclass[runningheads]{llncs}

\usepackage[T1]{fontenc}
\usepackage[margin=1in]{geometry}
\usepackage{amsmath,amssymb}
\usepackage{booktabs}
\usepackage{algorithm}
\usepackage[noend]{algpseudocode}
\usepackage{xcolor}
\usepackage{hyperref}
\usepackage{cleveref}
\hypersetup{colorlinks=true,linkcolor=blue!50!black,citecolor=green!40!black,urlcolor=blue!50!black}

\newcommand{\scheme}{\textup{\textsc{Winter Solstice}}}

\newcommand{\Hash}{\mathsf{H}}
\newcommand{\F}{\mathsf{F}}
\newcommand{\D}{\mathsf{D}}
\newcommand{\Trunc}{\mathsf{Trunc}}
\newcommand{\HPK}{\mathsf{HPK}}
\newcommand{\SALT}{\mathsf{S}}
\newcommand{\enc}[2]{\langle #1\rangle_{#2}}
\newcommand{\cat}{\,\|\,}
\newcommand{\DT}{\mathcal{D}_T}
\newcommand{\bits}{\{0,1\}}
\newcommand{\getsr}{\overset{\scriptscriptstyle\$}{\leftarrow}}

\begin{document}

\title{\scheme: A Compact Constant-Sum Winternitz One-Time Signature for Quantum-Secure Blockchains}
\titlerunning{\scheme}

\author{Markus Jakobsson \and Chanathip Namprempre \and Keir Finlow-Bates}
\authorrunning{M.~Jakobsson, C.~Namprempre, K.~Finlow-Bates}
\institute{Artema Labs}

\maketitle

% ======================================================================
\begin{abstract}
\setlength{\parindent}{2em}
We describe \scheme, a quantum-secure 
signature scheme in the Winternitz One-Time Signature (WOTS) family,
whose length and verification costs, when optimized based on the security needs
associated with blockchain token transfers, 
approach those of ECDSA. 

\scheme\ is based on a collection of technical constructions that provide 
{\em enough} security. 
For example, while it is imperative
to base hash-based signature schemes on well-analyzed hash primitives (such as SHA-256), the security offered by such primitives vastly exceeds the security needs
for the application considered: to authenticate and authorize a token transfer. 
Using a structure in which 
hash outputs are truncated to a length corresponding to a security parameter, and where
public keys are only disclosed at the time
of a transfer, we obtain a signature that meets the security needs to protect against forgery for a 
duration that conservatively exceeds the time between a signature being 
submitted to the mempool of a blockchain until the slowest plausible network having logged it. 
Furthermore, if 
each key pair is only  
used for {\em one} transaction, a practice advocated in the original Bitcoin white paper,
additional benefits are obtained:   
One-time signature schemes result in a 
simplified structure, which in turn translates to reduced complexity and associated enhanced security. 

We provide a configuration with 198-byte signatures that would take more than 1.42 years to break by an adversary with a computational power around 1 ZettaHashes per second, an estimate exceeding the current collective hash rate; and 
a 227-byte version that would take $335$ years for an adversary with the same computational power.
These security measurements relate to forgery of a signature whose public key has
been exposed by the initiation of a transfer. 
Since our proposed scheme is a one-time signature (OTS) scheme, the exposure only
lasts until the transfer is committed to, which is (assuming a settlement time of ten minutes and six blocks) a period of one hour. Outside of this interval, an attacker with the same computational power as above would need an expected 39 quintillion ($3.9 * 10^{19}$) years just to determine the public key from the address.

The name of our scheme pays tribute to Winternitz, on whose initial structures the scheme is based, while also indicating the hope the authors have that it may signal the end of dark days for Bitcoin. 

\end{abstract}

% ======================================================================
\section{Introduction}\label{sec:intro}

While long considered bullet-proof, ECDSA has recently emerged as a major liability, 
causing fears of catastrophic losses of blockchain protected assets, as well as an 
accompanying sagging of Bitcoin investor confidence, reflected in the form of contracting prices.
There are many contenders to replace ECDSA, but most would result in 
dramatic increases in terms of overhead, congestion and transaction fees.  
None of the prior proposals offers 
computational and storage overheads 
similar to those of ECDSA while also relying on firm security foundations.

At the heart of the problem lies the fact that 
Bitcoin~\cite{nakamoto2008} authorizes spending with ECDSA or Schnorr signatures~\cite{bip340} over secp256k1, which a large quantum computer running Shor's algorithm~\cite{shor1997} may be able to break. Additionally, ECDSA schemes based on curves that provide fewer than 192 bits of security have recently been deprecated by government agencies and industry around the world.
Hash-based signatures are the conservative alternative: they depend only on properties of a hash function, and Bitcoin {\em already} relies on SHA-256. 

Hash-based signatures can be classified as either being 
{\em stateful} (e.g., XMSS~\cite{rfc8391}) or {\em stateless} (e.g., SLH-DSA/SPHINCS+~\cite{fips205,sphincsplus2019}). Both types are believed to be 
secure, but existing schemes of these two types result in very large signatures: 
XMSS  and SPHINCS+  both measure their signature size in  kilobytes, and 
a WOTS+ signature is at least 720 bytes \cite{hulsing2013}. 

For comparison, an ECDSA signature is typically 72 bytes long. As storage space on blockchains such as Bitcoin carries a per-byte commercial cost, there is significant pressure to adopt a quantum-secure signature scheme that does not result in signatures that are  orders of magnitude larger in size.

We describe a methodology to streamline hash-based signatures
based on the relevant security needs, and introduce constructions to reduce signature size while avoiding any new
security assumptions. The resulting signature scheme, which we 
name \scheme, offers signature sizes that compete with ECDSA. 
In particular, with one parameter choice, we obtain signatures of length 
198 bytes and with an estimated computational cost 
for single-signature forgery corresponding to 1.42 years
 for an adversary with access to 1 ZettaHashes per second, an estimate exceeding the current Bitcoin collective hash rate; 
another parameter choice gives us signatures of length 227 bytes, forgeable in 335 years assuming the same amount of computing power.
A signature can only be forged {\em after} its associated public key is exposed in
the process of transferring funds, and (given that our scheme is an OTS), there is no
incentive to forge it after the transfer has completed. Outside this window, which is approximately an hour long, a would-be
attacker must (to begin with) derive a target public key from its associated address, which is the hash of the public key. This is understood not to be feasible.

It should be noted that efficiency enhancements are not tied only to the
structure of a signature, but also to how signatures can be used. As an example of this,
we describe system-wide efficiency enhancements that allow multiple UTXOs for the same address to be spent in the same transaction by signing with one signature, rather than signing every UTXO, resulting in significant blockchain space savings for typical crypto-exchange transactions.

In the UTXO model of Bitcoin, funds are locked to an \emph{address}, a short hash of a public key, and good practice is to spend each address only {\em once}~\cite[p.~6]{nakamoto2008}.
A one-time signature is then enough, provided it is short and its public key need not be sent.
Winternitz-type schemes are suitable under this requirement. Additional space is  saved by the verifier recomputing the public key from the signature rather than passing it in the transaction.

Kudinov and Nick~\cite{kudinovnick2025} survey hash-based signatures for Bitcoin and note that Bitcoin could be extended with an opcode that validates a single instance of WOTS-TW or WOTS+C, which they  
suggest would give signatures of about 256 bytes~\cite[App.~B.1]{kudinovnick2025}, but set it aside for a larger signature scheme that can sign multiple times.
\scheme{} 
furthermore 
uses the constant-sum encoding of Vaudenay~\cite{vaudenay1992}, which Zhang, Cui and Yu~\cite{zhang2023} showed to be size-optimal among Winternitz-style encodings, and reaches it by grinding a nonce as described in WOTS+C~\cite{wotsc2023}.

% ======================================================================
\section{Background}\label{sec:prelim}

\paragraph{Notation.}
All indices start at $0$.
$\Hash$ is a cryptographic hash function such as SHA-256~\cite{fips180}.
For a byte string $x$ and a positive integer $b$ divisible by 8, we denote by $\Trunc_b(x)$ the first $b/8$ bytes of $x$.
We also denote by $\enc{n}{\ell}$ the $\ell$-byte big-endian encoding of the integer $n$. Concatenation is denoted by $\cat$. Assigning a value chosen uniform-randomly from a set S to a variable $x$ is denoted $x \getsr S$.

\paragraph{Winternitz One-time Signatures.}
In a Winternitz OTS~\cite{merkle1989,buchmann2011,hulsing2013} scheme, the secret key is $N$ random values, and the public key is the set of the "tips" of $N$ hash chains, each of length $L$, started at those values.
A message digest is split into $N$ digits $c_j\in[0,L-1]$ where $0 \leq j \leq N-1$, and the signature reveals the $c_j$th element obtained by starting the chain at the $j$th secret value then hashing it forward $c_j$ times, each time taking the previous hash output as the input along with other values. (Since the index starts at 0, the $c_j$th element is the element with the index $c_j-1$.)
The verifier, in turn, hashes each revealed element forward to the end of its chain and compares the result with the public key.
Since anyone can hash forward, a signature component on a digit $c$ would also serve for any digits that are all at least as large as $c$.
Standard Winternitz schemes prevent this by appending a sequence of checksum digits so that, whenever the value encoded by the said sequence decreases, some values encoded by individual message digits increase, and vice versa.
The constant-sum encoding~\cite{vaudenay1992,perin2021,zhang2023} instead accepts only digit vectors with one fixed sum.
If two different digit vectors have the same sum, neither can be at least as large as the other in every position:
if $c'_i \ge c_i$ for all $i$ and $c' \ne c$, then $\sum_i c'_i > \sum_i c_i$.
So any admissible digest other than the signed one has at least one digit \emph{below} the signed digit,
and forging it means computing a chain value below the revealed one, i.e., inverting at least one hash chain.
For example, with two digits and sum of~8, the signed vector $(3,5)$ cannot be extended to $(4,4)$ or $(2,6)$ by solely hashing forward,
because each of them lowers one digit.
The fixed sum therefore does the job of the checksum, and no checksum chains are needed.
WOTS+C~\cite{wotsc2023,kudinovnick2025} obtains such vectors by trying counter values until the hashed digest has the required sum.

% ======================================================================
\section{The \scheme{} Scheme}\label{sec:scheme}

\subsection{Parameters}

\Cref{tab:params} lists the parameters.
We use two 
parameter sets as running examples: $\mathrm{A}=(w,N,G)=(10,12,120)$ and $\mathrm{B}=(10,13,128)$, both
using $\alpha=160$, $\kappa=128$ and $\nu=3$.

\begin{table}[th]
\centering
\caption{Parameters of \scheme.}\label{tab:params}
\begin{tabular}{@{}lll@{}}
\toprule
Symbol & Meaning & Constraint \\
\midrule
$w$ & bits per digest digit & $wN\le 256$ \\
$L=2^w$ & chain length & \\
$N$ & number of chains &  \\
$G$ & girth: bit length of chain elements and salt & $8\mid G$, $G\le 256$ \\
$\alpha$ & bit length of the address $\HPK$ & $8\mid \alpha$, $\alpha \le 256$ \\
$\kappa$ & bit length of each secret value $x_j$ & $8\mid\kappa$ \\
$\nu$ & nonce length in bytes & \\
$T$ & required digit sum & e.g. $\left\lceil \frac{N(L-1)}{2} \right\rceil
$\\
\bottomrule
\end{tabular}
\end{table}

\subsection{Building blocks}

\paragraph{Chain function.}
For chain $j\in[0,N-1]$, position $k\in[0,L-1]$, salt $\SALT\in\bits^G$, and value $v\in\bits^G \cup \bits^\kappa$,
\[
\F(k,j,\SALT,v) \;=\; \Trunc_G\bigl(\Hash(\enc{k}{4}\cat\enc{j}{4}\cat\SALT\cat v)\bigr).
\]
Each step of each chain of each key thus uses a different function, because the input is prefixed with its position, its chain index, and the key's salt.
The output is truncated to $G$ bits, the girth.

\paragraph{Chains.}
Given the secret value $x_j$ and salt $\SALT$, chain $j$ is
\[
\mathrm{ch}^0_{j,x_j}=\F(0,j,\SALT,x_j),\qquad \mathrm{ch}^k_{j,x_j}=\F(k,j,\SALT,\mathrm{ch}^{k-1}_{j,x_j})\quad(1\le k\le L-1),
\]
and its tip is $y_j=\mathrm{ch}^{L-1}_{j,x_j}$.

\paragraph{Digest.}
For a salt $\SALT$, message $M$, address $\HPK$, and nonce $n\in[0,2^{8\nu}-1]$,
\[
\D(\SALT,M,\HPK,n)=\Trunc_{wN}\bigl(\Hash(\SALT\cat M\cat\HPK\cat\enc{n}{\nu})\bigr),
\]
read as $N$ big-endian $w$-bit integers $(c_0,\dots,c_{N-1})$.
Because $\SALT$, $\HPK$, and the nonce have fixed lengths, the hash input is unambiguous. The digest length $wN$ is not tied to the girth~$G$: we choose $G \approx wN$
(\Cref{sec:algorithms}), so the two are equal for set~A ($wN = G = 120$) but not for
set~B ($wN = 130$, $G = 128$).

A digest is \emph{admissible} if it lies in
\[
\DT=\Bigl\{c\in[0,L-1]^N : \textstyle\sum_j c_j=T\Bigr\}.
\]

\paragraph{Address.} We let
$\HPK=\Trunc_\alpha\bigl(\Hash(y_0\cat\cdots\cat y_{N-1})\bigr)$.
We take $\alpha=160$, the size of the public-key hash in Bitcoin's P2PKH and P2WPKH outputs.

\subsection{Algorithms}\label{sec:algorithms}

We define the signature scheme \scheme{} as three algorithms described below and 
detailed 
in \Cref{alg:scheme}.

\paragraph{Key generation.} The key generation algorithm picks a fresh salt of length $G$ and $N$ secrets each of length $\kappa$, computes all $N$ chains to their tips, and hashes the tips into the address.
The address is published, for example, as the locking condition of an output.

\paragraph{Signing.} The signing algorithm tries nonces $n=0,1,2,\dots$ until the digest of the message is admissible.
It then reveals, for each chain $j$, the element at position $c_j$.
The signature is the salt, the nonce, and the $N$ revealed elements; the public key is not included.
Signing is deterministic: the salt and secrets are fixed at key generation, and the signer takes the first admissible nonce. Thus, signing the same message twice yields the same signature.

\paragraph{Verification.} The verification algorithm recomputes the digest from the salt, message, address, and nonce in the signature, and checks that the digits of the digest will sum to $T$.
It then continues each chain $j$ from $s_j$, applying exactly the steps $c_j+1,\dots,L-1$ that the signer applied, which yields the tip $y_j$.
The signature is valid if the truncated hash of the recomputed tips equals the address.
The checksum is essential: without it, a signature on digits $c$ could be reused for any digits that are all at least as large. An adversary's task would then be simplified to finding a second preimage that collides with a message digest some of whose digits are greater than before.

\begin{algorithm}[th]
\caption{\scheme{} key generation, signing and verification.}\label{alg:scheme}
\begin{algorithmic}[1]
\Function{KeyGen}{}
  \State $\SALT\getsr\bits^G$;\; $x_j\getsr\bits^\kappa$ for $j\in[0,N-1]$
  \For{$j=0$ \textbf{to} $N-1$}
     \State $\mathrm{ch}^0_{j,x_j}\gets\F(0,j,\SALT,x_j)$
     \For{$k=1$ \textbf{to} $L-1$} $\mathrm{ch}^k_{j,x_j}\gets\F(k,j,\SALT,\mathrm{ch}^{k-1}_{j,x_j})$ \EndFor
     \State $y_j \gets \mathrm{ch}^{L-1}_{j,x_j}$ 
  \EndFor
  \State $\HPK\gets\Trunc_\alpha(\Hash(y_0\cat\cdots\cat y_{N-1}))$
  \State \Return $\mathsf{sk}=(\SALT,x_0,\dots,x_{N-1},\HPK)$, $\mathsf{pk}=\HPK$
\EndFunction
\Statex
\Function{Sign}{$\mathsf{sk},M$}
  \State \textbf{parse} sk as $\SALT, x_0,\dots,x_{N-1}, \HPK$
  \State $n\gets 0$
  \While{$\sum_j c_j\neq T$ \textbf{where} $c\gets\D(\SALT,M,\HPK,n); c_1,\dots c_n \gets c$} $n\gets n+1$ \EndWhile
    \For{$j=0$ \textbf{to} $N-1$}
    \Comment{from a stored table or recomputed}
      \State $s_j\gets\mathrm{ch}^{c_j}_{j,x_j}$ \EndFor
  \State \Return $\sigma=(\SALT,n,s_0,\dots,s_{N-1})$
\EndFunction
\Statex
\Function{Verify}{$\HPK,M,\sigma$}
  \State parse $\sigma$ as $(\SALT,n,s_0,\dots,s_{N-1})$; \textbf{reject} if malformed
  \State $c\gets\D(\SALT,M,\HPK,n); c_1,\dots c_n \gets c$
  \If{$\sum_j c_j\neq T$} \Return \textbf{false} \EndIf
  \For{$j=0$ \textbf{to} $N-1$}
    \State $v\gets s_j$
    \For{$k=c_j+1$ \textbf{to} $L-1$} $v\gets\F(k,j,\SALT,v)$ \EndFor
    \State $y_j\gets v$
  \EndFor
  \State \Return $[\Trunc_\alpha(\Hash(y_0\cat\cdots\cat y_{N-1}))=\HPK]$
\EndFunction
\end{algorithmic}
\end{algorithm}

\paragraph{Signature format.}
A signature is the byte string
\[
\SALT\cat\enc{n}{\nu}\cat s_0\cat\cdots\cat s_{N-1}.
\]

\paragraph{Choosing $w$, $N$, and $G$.}
A forger must either find a new message whose $wN$-bit digest equals the signed one, or compute a $G$-bit chain element below a revealed one.
We therefore choose $G\approx wN$ and let $\min(wN,G)$ determine the security level of a parameter set.

The hardness of forging a signature for an address for which a signature has already been
published comes down to finding a second preimage for the one-way function in use, i.e., 
SHA256 truncated to $G$ bits. This is known to have a cost of $2^G$ in our context since all hash inputs in the proposed schemes are short. (For every proposed scheme, the combined length of the inputs is always shorter than the SHA256 block size of 512 bits.)  As for quantum attacks, given that typical fault-tolerant quantum architectures execute elementary logical gates at least three orders of magnitude ($10^3$x) slower than classical computers, quantum attacks, including the Grover's search algorithm~\cite{grover1996} with massive amount of parallelization, are ineffective against our proposed schemes. Factoring in decoherence leading to limits on quantum computers' circuit depth (e.g., 
NIST's $2^{40}$-gate threshold corresponding to 1 year of computation), it is clear that quantum attacks  
will not offer an advantage to attackers wishing to find second-preimage collisions.  

\paragraph{Security.}
The security analysis of our scheme is an adaptation of the analysis by H\"{u}lsing \cite{hulsing2013}, adapted for the use of hash chains with parameterized girth, the salt for every hash application on the chains, and the use of a fixed valued checksum without any additional checksum chains. The hash function, namely SHA256, is modeled as a random oracle. 

Security can be broken down into security {\em at rest} and security {\em during a transfer}. At rest, an attacker sees only the address (i.e., {\em not} the public key,) and must find a preimage of a 160-bit truncated hash (namely the address.) Doing so requires about $2^{160}$ work, or $2^{160}/U$ against any of $U$ addresses at once. 

During a transfer, an attacker may observe a message-signature pair and attempt to:
\begin{enumerate}
    \item
find a second message whose $wN$-bit digest equals the already signed message ($wN$ = 120 for set A and 130 for set B; 
\item invert a $G$-bit chain step ($G$ = 120 or 128) and then find a message whose digest is consistent with the inverted chain (this attack route requires more than a single inversion, but for simplicity of analysis, we only assume that one inversion is needed); or
\item find an input value whose hash, when applied to the value along with the position and other inputs,  collides with a value on one of the chains before reaching the public key component on the said chain. 
\end{enumerate}
These three routes correspond to a second pre-image attack, a pre-image attack, and a second pre-image attack requiring about $2^{wN}$, $2^{G}$, and $2^{G}$ hash queries, respectively.

The salt, unknown until signing, prevents an attacker who chooses the message from pre-computing digest collisions. The time estimates we give are lower bounds on the attacker's time. The lower bound  corresponds to an amount of work of $2^G/(2NL^2)$ hash function computations, which includes the loss of the security reduction\footnote{See~\cite{hulsing2013} Section 3 for the concrete bound and Section 3.3 for the time bound.}, at $2^{70}$ hashes per second.  

The parameters we have chosen give millennia of security at rest. To reduce signature size, we accept a lower but still ample security level of more than a year against attacks during transfer. This is more than enough given that a transfer lasts from minutes to, at worst, days. Since domain separation (through the inclusion of position and chain index in hash applications) is not employed in the W-OTS scheme of \cite{hulsing2013} on which our bounds are based, our attack time estimates are extremely conservative.

% ======================================================================
\section{Sizes and Costs}\label{sec:sizes}

\paragraph{Sizes.} Recall that a \scheme{} signature is of the form $\SALT\cat\enc{n}{\nu}\cat s_0\cat\cdots\cat s_{N-1}$.
With all lengths in bytes,
\begin{align*}
|\sigma| &= |\SALT| + |\text{nonce}| + |s_0| + \ldots + |s_{N-1}| \\
&= \underbrace{G/8}_{\text{salt}} + \underbrace{\nu}_{\text{nonce}} + \underbrace{N\cdot G/8}_{\text{chain elements}}, \\
|\HPK| &= \alpha/8, \qquad \text{ and } \qquad |\mathsf{sk}| = G/8 + N\kappa/8 + \alpha/8.
\end{align*}
For the parameter set $\mathrm{A} = (w,N,G)=(10,12,120)$, we have that $|\sigma| = 15+3+12\cdot15 = 198$ bytes.
For the parameter set $\mathrm{B}=(10,13,128)$, $|\sigma| = 16+3+13\cdot16 = 227$ bytes. 
 
The 20-byte address $\HPK$ is the only key material on chain; it is not a part of a signature.

Key generation computes all $NL$ chain elements and one address hash totaling $NL+1$ hash calls.
For signing, the signer may keep all chain elements in a table of $NLG/8$ bytes, or recompute $\sum_j(c_j+1)=T+N$ chain steps when signing. It also needs to spend time finding a nonce that would work. The cost for this "nonce grinding" step is described below. For verification, because every admissible digest has digit sum $T$, the verifier always computes
\[
\sum_j (L-1-c_j) \;=\; N(L-1)-T
\]
chain steps, plus one digest and one address hash.
The verification cost is the same for every signature. \Cref{tab:sizes} shows the parameters, relevant sizes, and number of hash applications corresponding to sets~A and~B.

\begin{table}[th]
\centering
\caption{Sizes and costs of the two running parameter sets ($\alpha=160$, $\kappa=128$, $\nu=3$).}\label{tab:sizes}
\setlength{\tabcolsep}{5pt}
\begin{tabular}{@{}lrrrrrrrr@{}}
\toprule
Set & $w$ & $N$ & $G$ & $|\sigma|$ & $|\mathsf{sk}|$ & Chain table & KeyGen hashes & Verify hashes \\
\midrule
A & 10 & 12 & 120 & 198\,B & 227\,B & 180\,KiB & 12{,}289 & 6{,}140 \\
B & 10 & 13 & 128 & 227\,B & 244\,B & 208\,KiB & 13{,}313 & 6{,}651 \\
\bottomrule
\end{tabular}
\end{table}

\paragraph{Nonce grinding.}
The probability that one nonce gives an admissible digest is the number of vectors in $[0,L-1]^N$ with sum $T$,
divided by $L^N$:
\[
p \;=\; \frac{|\DT|}{L^N} \;=\; \frac{1}{L^N}\sum_{i=0}^{\lfloor T/L\rfloor}(-1)^i\binom{N}{i}\binom{T-iL+N-1}{N-1}
\]
(see also~\cite[Eq.~(1)]{kudinovnick2025}).
Choosing $T$ at the mean $N(L-1)/2$ makes $p$ as large as possible~\cite{zhang2023}.
Since each digit has variance $(L^2-1)/12$, the normal approximation to the digit sum gives
\[
p \;\approx\; \sqrt{\frac{6}{\pi N(L^2-1)}}\;
\exp\!\left(-\,\frac{6\,\bigl(T-N(L-1)/2\bigr)^2}{N(L^2-1)}\right),
\]
where the exponential factor is $1$ at the mean.
The approximation is within about 1\% at the mean and about 10\% too small for the raised targets of
\Cref{sec:verifycost}; all values of $p$ in this paper are computed from the exact sum.
The number of nonces tried is geometric with mean $1/p$, and the probability that none of the $2^{8\nu}$ nonces
works is $(1-p)^{2^{8\nu}}$.
At the mean target, $1/p\approx2{,}599$ for set A and $1/p\approx2{,}703$ for set B, and even a 2-byte nonce would
fail for only about $3\cdot10^{-11}$ of messages.
(The raised targets considered in \Cref{sec:verifycost} need far more tries, $1/p\approx120{,}130$ for A+ and $181{,}864$ for B+, for which a 2-byte nonce would fail for 58\% and 70\% of messages.)
We therefore use $\nu=3$, for which the probability of failure is below $10^{-40}$ for all four sets.

\paragraph{Trading size for verification time.} 
For Winternitz OTS, the size $d$ of a message digest is equal to $wN$. For a given value of $d$, the value $w$ is inversely proportional to $N$. Clearly, the smaller $N$ is, the smaller the signature. However, since $L=2^w$ and since the verification time is $N(L-1) - T$, decreasing $N$ at the expense of increasing $w$ leads to an exponential increase in the verification time. The two parameter sets use a reasonably small $w$ to keep the number of verification hashes sufficiently low but truncate the hash outputs so as to offset the effect of $N$ that needs to be large enough to maintain a reasonable security level. (See \Cref{tab:tradeoff}.)
A target sum above the mean would reduce verification work further at the cost of more grinding by the signer~\cite{kudinovnick2025,hypercube2025}.

\begin{table}[t]
\centering
\caption{Signature size against verification and signer's grinding cost at the mean target, $\nu=3$.}\label{tab:tradeoff}
\setlength{\tabcolsep}{5pt}
\begin{tabular}{@{}lrrrrrr@{}}
\toprule
Set & $w$ & $N$ & $|\sigma|$ & Verify hashes & Expected nonces $1/p$ \\
\midrule
A & 10 & 12 & 198\,B & 6{,}140 & {2,599} \\
B & 10 & 13 & 227\,B & 6{,}651 & {2,703} \\
\bottomrule
\end{tabular}
\end{table}

\begin{table}[th]
\centering
\caption{Signature and public-key sizes in bytes. For \scheme{} the hash of the public key is the address.}

\label{tab:compare}
\begin{tabular}{@{}lrrr@{}}
\toprule
Scheme & Signature & Public key & Post-quantum \\
\midrule
ECDSA (secp256k1, DER) & $\approx72$ & 33 & no \\
Schnorr (BIP-340)~\cite{bip340} & 64 & 32 & no \\
WOTS+ 
~\cite{hulsing2013} & 720 & 720 & yes \\
SHRINCS, stateful path~\cite{shrincs2026,guillemet2026} & 548--4{,}619 & 48 & yes \\
SHRINCS, stateless path~\cite{shrincs2026,guillemet2026} & 5{,}777 & 48 & yes \\ \hline
\scheme{} set $\mathrm{A}$ & 198 & 20 & yes \\
\scheme{} set $\mathrm{B}$ & 227 & 20 & yes \\
\bottomrule
\end{tabular}
\end{table}

\paragraph{Comparison.}
\Cref{tab:compare} places these sizes alongside other schemes.
SHRINCS signs many times per key and has a stateless fallback, whereas \scheme{} signs once, so the comparison is of the size of a single spend.

%======================================================================
% ======================================================================
\section{Verification Cost and Block Validation}\label{sec:verifycost}

Every full node verifies every signature in every block, so a signature scheme for Bitcoin must bound
the work a single signature can impose.
This section measures that work in SHA-256 compressions, fixes a criterion for acceptable block-verification time
on the slowest hardware we expect nodes to use, and derives from measurements the largest verification cost per
signature that meets it.
We then apply it to the candidate sets $\mathrm{A}=(w,N,G)=(10,12,120)$ and $\mathrm{B}=(10,13,128)$, with 198-byte
and 227-byte signatures.
All measurements are listed in \autoref{app:measurements}. 

\paragraph{SHA-256 compressions.}
SHA-256~\cite{fips180} pads an $\ell$-byte message with a single \texttt{0x80} byte, zero bytes, and the
8-byte message length, so that the padded message is a whole number of 64-byte blocks.
It then applies the compression function, 64 rounds that fold one block into the 32-byte state, once per block.
Hashing $\ell$ bytes therefore costs
\[
  \mathrm{comp}(\ell) \;=\; \left\lceil \frac{\ell+9}{64} \right\rceil
\]
compressions: one for $\ell\le 55$, two for $56\le\ell\le 119$, and so on.
The compression function dominates the running time of SHA-256, so we count work in compressions rather than
in hash calls; time on a given machine is the count multiplied by that machine's time per compression.
This is also the unit used by Kudinov and Nick~\cite{kudinovnick2025}.

For \scheme{}, there are three sources of hash costs:
\begin{itemize}
  \item \emph{Chain step} $\F$: the input $\enc{k}{4}\cat\enc{j}{4}\cat\SALT\cat v$ has $8+2G/8$ bytes, at most 55 for
        every $G\le 188$, so each step is exactly one compression.
  \item \emph{Digest} $\D$: the input $\SALT\cat M\cat\HPK\cat\enc{\mathit{nonce}}{\nu}$ has $G/8+|M|+\alpha/8+\nu$ bytes.
        For a 32-byte transaction sighash this is $15+32+20+3=70$ bytes for set A and $16+32+20+3=71$ for set B, so $c_D=2$
        compressions.
  \item \emph{Address} $\HPK$: the input is the $N$ chain tops, $NG/8$ bytes, so $c_A=\lceil (NG/8+9)/64\rceil$:
        $c_A=3$ for set A (180-byte input) and $c_A=4$ for set B (208-byte input).
\end{itemize}
Verification performs $N(L-1)-T$ chain steps (\Cref{sec:sizes}), so it costs
\[
  C_{\mathrm{verify}} \;=\; N(L-1)-T + c_D + c_A
\]
compressions, the same for every valid signature.
With the target at the mean, $T=\lceil N(L-1)/2\rceil$, this is $6{,}138+2+3=6{,}143$ for set A and
$6{,}649+2+4=6{,}655$ for set B.
Raising $T$ lowers the cost one compression at a time, at the price of more nonce grinding for the signer (see \Cref{sec:sizes}).

\paragraph{Today's validation budget.}
Bitcoin bounds the signature work in each block, by two mechanisms.
ECDSA checks in legacy and SegWit~v0 scripts count against a block-wide limit of $80{,}000$ units of
\emph{signature-operation cost}~\cite{bip141}: a check in legacy script costs 4 units and a check in a SegWit~v0
witness costs 1, so a block contains at most $80{,}000$ SegWit ECDSA checks or $20{,}000$ legacy ones, however small
its transactions.
This is a cap, not a charge: consensus does not price signature checks in block weight, and only Bitcoin Core's relay
policy treats a transaction with many checks for its size as if it were larger.
Tapscript~\cite{bip342} instead ties verification work to block space: each input receives a validation budget of
$50$ plus its witness size in bytes, and every Schnorr check consumes 50 units of it.
The block weight limit of $4\cdot10^6$ weight units then admits at most about $80{,}000$ Schnorr checks, the same
bound as for ECDSA.
The worst-case block today is therefore one that carries $80{,}000$ signature checks.

\paragraph{Reference hardware and criterion.}
We take as reference the slowest hardware on which we expect nodes to run: a Raspberry Pi~4 (2019, four Cortex-A72
cores at 1.5\,GHz), which has no SHA-256 instructions.
On it, libsecp256k1 verifies a Schnorr signature in $227\,\mu$s on one core and 17{,}404 signatures per second on all
four, so a worst-case block of $80{,}000$ Schnorr checks takes $4.6$\,s.
We regard about 5\,s as acceptable for such a block, and adopt the criterion:
\emph{a worst-case block of \scheme{} signatures must verify on the reference hardware, using all its cores, no
slower than a worst-case block of Schnorr signatures.}
On the same board a \scheme{} chain step takes $0.49\,\mu$s on one core, and four cores compute
$7.96\cdot10^6$ chain steps per second.

\paragraph{The bound per signature.}
A block filled with single-signature \scheme{} inputs holds at most
\[
  n \;=\; \frac{4\cdot10^6}{4\cdot 41 + |\sigma| + 2}
\]
signatures, counting 41 non-witness bytes per input at four weight units each, and the signature with its two
bytes of witness framing at one weight unit per byte: $10{,}989$ for set A and $10{,}178$ for set B.
Let $\rho$ be the number of SHA-256 compressions that take as long as one Schnorr verification on the same hardware,
\[
  \rho \;=\; \frac{t_{\mathrm{Schnorr}}}{t_{\mathrm{comp}}},
\]
where $t_{\mathrm{Schnorr}}$ is the time to verify one Schnorr signature and $t_{\mathrm{comp}}$ the time for one
compression.
Spreading the time of $80{,}000$ Schnorr verifications across $n$ signatures gives
\[
  C_{\max} \;=\; \frac{80{,}000\,\rho}{n} \;=\; 0.02\,\rho\,\bigl(166+|\sigma|\bigr)
\]
compressions per signature.
On the Raspberry Pi~4 we measured
\[
  \rho \;=\; \frac{226.6\,\mu\mathrm{s}}{0.493\,\mu\mathrm{s}} \;=\; 460
\]
on one core, and $457$ from the throughputs on all four ($7.96\cdot10^6$ compressions and $17{,}404$ Schnorr
verifications per second), which gives $C_{\max}=3{,}329$ for set A and $3{,}594$ for set B.
At a fixed budget of 5\,s instead of the measured 4.6\,s, the same board allows $3{,}621$ and $3{,}910$.

\paragraph{Two options for the candidate sets.}
With the target at the mean, sets A and B do not meet the criterion: they cost $6{,}143$ and $6{,}655$ compressions,
$1.8\times$ the bound, and a full block of either takes about 8.5\,s on the Raspberry Pi~4 (\Cref{app:blocktimes}).
There are two ways to resolve this, and they place the cost on different parties.

\emph{Option 1: retire hardware without SHA instructions.}
Keep $T$ at the mean, so that signing stays fast, and take as reference the slowest hardware with SHA-256
instructions instead of the Raspberry Pi~4.
On the Xeon with SHA instructions, a full block of either set verifies in 1.1\,s, about as long as a worst-case
Schnorr block on the same machine.
The Raspberry Pi~4 would still validate blocks, since 8.5\,s is small against the ten-minute block interval, but it
would no longer meet the criterion, and initial synchronization would take correspondingly longer.
Pre-2020 Intel desktop processors are affected less: at Kudinov and Nick's per-compression times~\cite{kudinovnick2025},
four such cores verify a full block of either set in 2.3--2.8\,s, within the Raspberry Pi~4's time for a worst-case
Schnorr block, although four to five times their own.
The cost of this option falls on node operators, who would be expected to run hardware from roughly the last five
years.

\emph{Option 2: raise the target.}
Keep the Raspberry Pi~4 as reference, and raise $T$ until the verification cost equals the bound: $T=8{,}952$ for set A
and $T=9{,}711$ for set B, which we call A+ and B+.
A full block of either then verifies in 4.6\,s on the Raspberry Pi~4, the same as a worst-case Schnorr block, and the
signature size is unchanged.
The cost moves to the signer, who needs far more nonce tries (\Cref{tab:options}).
On the ESP32-S3, with its SHA-256 peripheral and the measured $8.1\,\mu$s and $8.6\,\mu$s per nonce try, expected
signing time rises from about 55\,ms to 1.0\,s for A+ and 1.6\,s for B+.
Because the number of tries is geometrically distributed, the 95th percentile is about three times the mean, so one
signature in twenty takes longer than about 3.0\,s and 4.7\,s respectively.
A hardware wallet that computes SHA-256 in software, at about $25\,\mu$s per hash on the same processor, would take
about 3.5 times as long, roughly 3.6\,s and 5.4\,s on average.
Since a hardware wallet already waits for its user to confirm each transaction, these times may well be acceptable,
but they are noticeably slower than signing with ECDSA or Schnorr today.

\begin{table}[t]
\centering
\caption{The two options for the candidate sets. Verification times are for a full block of single-signature inputs
on four cores; signing times are expected values on the ESP32-S3 with its SHA-256 peripheral, from the measured chain-step time
and per nonce try (\Cref{tab:esp32ab}).}\label{tab:options}
\small
\setlength{\tabcolsep}{4pt}
\begin{tabular}{@{}llrrrrr@{}}
\toprule
& & & & \multicolumn{2}{c}{block verification} & ESP32-S3 signing \\
\cmidrule(lr){5-6}
Set & Target & $T$ & $C_{\mathrm{verify}}$ & Raspberry Pi 4 & Xeon (SHA) & mean (95th pct.) \\
\midrule
A & mean & 6{,}138 & 6{,}143 & 8.5\,s & 1.1\,s & 54\,ms (96\,ms) \\
A & 5\,s budget & 8{,}660 & 3{,}621 & 5.0\,s & 0.7\,s & 0.5\,s (1.4\,s) \\
A+ & Pi 4 bound & 8{,}952 & 3{,}329 & 4.6\,s & 0.6\,s & 1.0\,s (3.0\,s) \\
\midrule
B & mean & 6{,}650 & 6{,}655 & 8.5\,s & 1.1\,s & 57\,ms (104\,ms) \\
B & 5\,s budget & 9{,}395 & 3{,}910 & 5.0\,s & 0.7\,s & 0.7\,s (2.0\,s) \\
B+ & Pi 4 bound & 9{,}711 & 3{,}594 & 4.6\,s & 0.6\,s & 1.6\,s (4.7\,s) \\
\bottomrule
\end{tabular}
\end{table}

The choice need not be all or nothing.
The target can be set anywhere between the mean and the bound, and \Cref{tab:options} shows the intermediate case of a
fixed 5\,s budget on the Raspberry Pi~4, which more than halves the signing time of A+ and B+.
Raising $T$ does not weaken security: a forger must still lower at least one digit, and a higher target leaves the
revealed chain values closer to the chain tops, so a forger has more chain positions to invert.

\paragraph{Other hardware.}
Faster hardware only widens the margin.
On a 2.3\,GHz Intel Xeon with SHA instructions, a worst-case Schnorr block takes $1.03$\,s on four cores, and a block
of A+ or B+ signatures $0.61$\,s.
On pre-2020 Intel processors without SHA instructions, Kudinov and Nick report $28\,\mu$s per Schnorr verification
and $0.135$--$0.168\,\mu$s per compression~\cite{kudinovnick2025}, so $\rho$ is lower, 167--207, because
elliptic-curve arithmetic is fast there while hashing is not.
\scheme{} therefore costs relatively more than Schnorr on these processors, but in absolute terms a block of A+ or B+
signatures takes about 1.2--1.5\,s on four cores.
The $N$ chains of one signature are independent, so these processors can also hash them in parallel with AVX2, eight
at a time, which narrows the gap further.
Processors with SHA instructions, standard on AMD processors since 2017, recent Intel generations, Apple silicon and
the Raspberry Pi~5, are faster still; Bitcoin Core already uses these instructions when present.
The measurements also show that $\rho$ varies far less across hardware than raw hashing speed: 460 on the Raspberry Pi~4
and 585--606 on the Xeon with SHA instructions, because hardware that is slow at hashing is also slow at elliptic-curve
arithmetic.

\paragraph{Enforcing the bound in consensus.}
The count $n$ above assumes one signature per input, which is the normal case for a spend from a single address.
A script could instead perform several \scheme{} checks in one input, as in a threshold policy, paying the
164 weight units of non-witness data once rather than per signature.
A block can then hold up to $4\cdot10^6/(|\sigma|+2)$ signatures, about $20{,}000$ of set A and $17{,}500$ of set B, and the
bound tightens to $0.02\,\rho\,(|\sigma|+2)$ compressions per signature, about $1{,}800$ for set A and $2{,}100$ for set B.
Rather than depend on how transactions are laid out, the opcode that verifies a \scheme{} signature should
carry an explicit validation cost, as BIP~342 does for Schnorr signatures~\cite{bip342}.
We propose charging each \scheme{} check
\[
  \left\lceil 50\cdot C_{\mathrm{verify}}/\rho_{\mathrm{ref}} \right\rceil
\]
units of the input's validation budget, its cost in Schnorr verifications on the reference hardware, with
$\rho_{\mathrm{ref}}=460$ from our measurements: 362 units for A+ and 391 for B+.
The charge is rounded to whole budget units rather than whole Schnorr verifications, so that a signature is not
charged for up to one verification it does not perform.
Tapscript's budget of $50$ plus the witness size gives a single-signature input $50+|\sigma|+2$ units, 250 for set A
and 279 for set B, so under that rule A+ and B+ would each need about 112 bytes of padding.
We therefore propose that the budget of an input that spends with \scheme{} also count its non-witness bytes at their
weight, $50+4\cdot41+|\sigma|+2$ units, which is 414 for set A and 443 for set B and covers the charge of A+ and B+.
Each further signature in the same input brings only its own witness bytes and must carry the rest as padding, so
its verification cost is paid for in block space.
Because the budget grows only with block weight, no block can then demand much more verification time than a
worst-case Schnorr block on the reference hardware, however its signatures are arranged.
The alternative, following the ECDSA model, would count each \scheme{} check against the $80{,}000$ block limit
as $\lceil C_{\mathrm{verify}}/\rho_{\mathrm{ref}}\rceil$ units of signature-operation cost.
That also caps a block's total verification time, but it is not tied to block space: a block could exhaust its
signature-operation limit with weight to spare, which complicates block construction and fee estimation.
This is the reason Tapscript replaced the block-wide count with a per-input budget, and we follow it.

\paragraph{Operation and initial synchronization.}
The criterion bounds the worst case.
In normal operation the cost is lower, because a node verifies transactions when they enter its mempool and caches
the results, so most signatures in a new block have already been checked.
Initial block download is the most demanding case, since every historical signature is verified once; a node that, on the reference hardware, 
syncs a long history of \scheme{} transactions will spend at most as long on their signatures as it would on
the same number of worst-case Schnorr blocks.

% ======================================================================
\section{Related Work}\label{sec:related}

Lamport's one-time signature~\cite{lamport1979} and Winternitz's chaining improvement, published by Merkle~\cite{merkle1989}, are the basis of hash-based signatures. WOTS+~\cite{hulsing2013} is the variant used in XMSS~\cite{rfc8391} and SPHINCS+~\cite{sphincsplus2019,fips205}.
Constant-sum encodings were provided by Vaudenay~\cite{vaudenay1992}, and given efficient encoders by Perin et al.~\cite{perin2021}. Zhang, Cui and Yu~\cite{zhang2023} proved them size-optimal in the Winternitz framework.
WOTS+C~\cite{wotsc2023} reaches the constant-sum set by grinding a counter and can also force some digits to zero to drop chains. \scheme{} uses the first idea but not the second.
Khovratovich, Kudinov and Wagner~\cite{hypercube2025} map messages near the top of the chains to cut verification time.
For Bitcoin, Kudinov and Nick~\cite{kudinovnick2025} survey hash-based schemes and propose single-instance WOTS+C as an opcode-level option but do not offer details on how to implement this. 
SHRINCS~\cite{shrincs2026} is a draft BIP combining stateful and stateless hash-based signatures, whose wallet-side consequences are discussed by Guillemet~\cite{guillemet2026}.

% ======================================================================
\section{Conclusion}\label{sec:conclusion}

\scheme{} is a constant-sum Winternitz one-time signature with long chains, truncated chain elements and public-key recovery against a 20-byte address.
Its signatures are $G/8+\nu+NG/8$ bytes, 
198 to 227 bytes 
for our running examples, and every signature costs the same $N(L-1) - T$ chain steps to verify.
The choice of the chain length $L$ 
trades signature size against verification time.

% ======================================================================
\bibliographystyle{splncs04}
\bibliography{references}

\appendix
% ======================================================================
\section{Verification and Hashing Measurements}\label{app:measurements}

This appendix collects every timing measurement behind \Cref{sec:verifycost}.
Costs are given in SHA-256 compressions (one per 64-byte block, \Cref{sec:verifycost}); a \scheme{} chain step is
exactly one compression.
We measure the candidate parameter sets $\mathrm{A}=(w,N,G)=(10,12,120)$, with a 198-byte signature, and
$\mathrm{B}=(10,13,128)$, with a 227-byte signature, each with two targets: $T$ at the mean, and $T$ raised to the
Raspberry Pi~4 bound, written A+ and B+.
All four were run end-to-end on the ESP32-S3 (\Cref{app:esp32}).
Their block-verification times on the Raspberry Pi~4 and the server (\Cref{app:blocktimes}) are derived from the
measured cost of one chain step, which is the same single compression for every $G\le188$.

\subsection{Platforms and method}

\begin{table}[h]
\centering
\caption{Measurement platforms.}\label{tab:platforms}
\small
\begin{tabular}{@{}lll@{}}
\toprule
Platform & Processor & SHA-256 support \\
\midrule
Cloud server & Intel Xeon, 2.3\,GHz, 4 vCPUs & SHA-NI \\
Raspberry Pi 4 & Model B Rev~1.1 (2019), 4 cores, 1.5\,GHz & none \\
ESP32 & S3 Supermini, 2 cores, 240\,MHz & peripheral \\
\bottomrule
\end{tabular}
\end{table}

\paragraph{Software.}
Schnorr (BIP-340) and ECDSA verification use libsecp256k1 through the Rust \texttt{secp256k1} crate (version 0.29).
On the server and the Raspberry Pi, SHA-256 is the Rust \texttt{sha2} crate (version 0.11), which uses SHA-NI when
present and portable code otherwise; OpenSSL~3.5.5 (\texttt{openssl speed -evp sha256}) gives an independent figure
on the Pi.
The \emph{library} path hashes each chain step through the general \texttt{Sha256} interface of our reference
implementation; the \emph{optimized} path keeps one prepared 64-byte block per chain, rewrites only the step index and
chain value, and calls the compression function directly, as a node's verifier would.
On the ESP32-S3, the firmware drives the SHA-256 peripheral either through the \texttt{esp-hal} driver or directly
through its registers (\Cref{app:esp32}). 
Multi-core figures run one independent workload per core. \Cref{tab:platforms} summarizes the aspects of the platforms as discussed here.

\paragraph{Checks.}
For test vectors in all four sets, the keys and signatures produced by the Rust implementation, on the server and on
the ESP32-S3, are byte-identical to those of the Python reference implementation, and the Python reference verified
all 400 signatures produced on the ESP32-S3 in the benchmark run of \Cref{tab:esp32ab}.

\subsection{Cloud server (Intel Xeon, SHA-NI)}

\begin{table}[h]
\centering
\caption{Single-core timings on the cloud server. The two runs were made at different times on a shared virtual
machine; their difference shows the run-to-run variation of that environment.}\label{tab:x86}
\begin{tabular}{@{}lrr@{}}
\toprule
Operation & Run 1 & Run 2 \\
\midrule
Schnorr verification (libsecp256k1) & $28.0\,\mu$s & $36.9\,\mu$s \\
ECDSA verification (libsecp256k1) & $30.6\,\mu$s & $43.7\,\mu$s \\
Chain step, optimized & $46.2$\,ns & $63$\,ns \\
Chain step, library path & $54.1$\,ns & -- \\
$\rho$ = Schnorr / chain step (optimized) & 606 & 585 \\
\bottomrule
\end{tabular}
\end{table}

\Cref{tab:x86} shows the results on the cloud server. At the optimized chain-step time of run~1, one core verifies a signature of set A in $46.2\,\textrm{ns} * 6,143 = 0.28$\,ms and of set A+ in
$46.2\,\textrm{ns} * 3,329 = 0.15$\,ms, about $C_{\mathrm{verify}}/\rho = 6,143/606 \approx$ 10 and $3,329/606 \approx$ 5.5 Schnorr verifications.
With all four vCPUs (run 2), the server verified 77{,}516 Schnorr signatures per second and computed
$60.4\cdot10^6$ chain steps per second, so a worst-case block of 80{,}000 Schnorr checks takes 1.03\,s.

\subsection{Raspberry Pi 4 (no SHA instructions)}

The first OpenSSL run on this board returned results at 40\% of the expected speed.
The firmware reported under-voltage, with status \texttt{0x50005}, and held the processor at 600\,MHz.
With an adequate power supply the status was \texttt{0x0} and the processor ran at 1.5\,GHz for all later measurements.
We give both, because the throttled run shows how much a misconfigured node loses.

\begin{table}[h]
\centering
\caption{OpenSSL SHA-256 throughput on the Raspberry Pi 4. Per-compression time is derived from the 16\,KiB
column, where per-call overhead is negligible.}\label{tab:pi-openssl}
\begin{tabular}{@{}lrrr@{}}
\toprule
& 600\,MHz (throttled) & 1.5\,GHz, 1 core & 1.5\,GHz, 4 cores \\
\midrule
16-byte messages, hashes/s & 346{,}000 & 845{,}000 & 3{,}450{,}000 \\
\quad time per hash & $2.89\,\mu$s & $1.18\,\mu$s & -- \\
16\,KiB messages, MB/s & 56.6 & 141.5 & 563.0 \\
\quad time per compression & $1.13\,\mu$s & $0.452\,\mu$s & -- \\
\quad compressions/s & $0.88\cdot10^6$ & $2.21\cdot10^6$ & $8.80\cdot10^6$ \\
\bottomrule
\end{tabular}
\end{table}

\Cref{tab:pi-openssl} and \Cref{tab:pi} show the results on the Raspberry Pi 4. A short message through OpenSSL's general interface costs about $0.73\,\mu$s of per-call overhead on top of the
compression itself; a verifier that calls the compression function directly avoids it.
Four cores give $3.98\times$ the single-core rate, so the cooled board did not throttle under full load.

\begin{table}[h]
\centering
\caption{Signature verification and chain steps on the Raspberry Pi 4 at 1.5\,GHz.}\label{tab:pi}
\begin{tabular}{@{}lr@{}}
\toprule
Operation & Result \\
\midrule
Schnorr verification, 1 core & $226.6\,\mu$s \\
ECDSA verification, 1 core & $229.2\,\mu$s \\
Chain step (optimized, portable \texttt{sha2}), 1 core & $0.493\,\mu$s \\
$\rho$ = Schnorr / chain step & 460 \\
Schnorr verifications per second, 4 cores & 17{,}404 \\
Chain steps per second, 4 cores & $7.96\cdot10^6$ \\
\bottomrule
\end{tabular}
\end{table}

\subsection{Derived block-verification times}\label{app:blocktimes}

A block of weight $4\cdot10^6$ holds $n=4\cdot10^6/(166+|\sigma|)$ single-signature inputs (\Cref{sec:verifycost}).
With $R_S$ Schnorr verifications and $R_C$ compressions per second on all cores, a worst-case Schnorr block takes
$80{,}000/R_S$ seconds and a block of \scheme{} signatures costing $C$ compressions each takes $nC/R_C$ seconds.
Equating the two gives the largest per-signature cost that is no slower than today's worst case,
$C_{\mathrm{eq}} = 80{,}000\,R_C/(n\,R_S)$.

For sets A and B with the target at the mean, $T=\lceil N(L-1)/2\rceil$, a signature costs
\[
C = \underbrace{N(L-1)-T}_{\text{chain steps}} + \underbrace{2}_{\text{digest}} + \underbrace{\lceil (NG/8+9)/64\rceil}_{\text{address}},
\]
that is $6{,}138+2+3=6{,}143$ compressions for set A ($T=6{,}138$) and $6{,}649+2+4=6{,}655$ for set B ($T=6{,}650$).
A block holds $n=10{,}989$ set-A inputs or $10{,}178$ set-B inputs.

\begin{table}[h]
\centering
\caption{Block-verification times on all cores.
The \scheme{} rows are blocks filled with single-signature inputs.}\label{tab:blocktimes}
\begin{tabular}{@{}lrr@{}}
\toprule
Block & Raspberry Pi 4 & Cloud server \\
\midrule
80{,}000 Schnorr checks (today's worst case) & 4.60\,s & 1.03\,s \\
10{,}989 set-A signatures (198\,B, 6{,}143 compressions) & 8.48\,s & 1.12\,s \\
10{,}178 set-B signatures (227\,B, 6{,}655 compressions) & 8.51\,s & 1.12\,s \\
10{,}989 set-A+ signatures (198\,B, 3{,}329 compressions) & 4.60\,s & 0.61\,s \\
10{,}178 set-B+ signatures (227\,B, 3{,}594 compressions) & 4.60\,s & 0.61\,s \\
\midrule
$C_{\mathrm{eq}}$ for set A & 3{,}329 & 5{,}673 \\
$C_{\mathrm{eq}}$ for set B & 3{,}594 & 6{,}124 \\
\bottomrule
\end{tabular}
\end{table}

With the target at the mean, neither candidate meets the criterion of \Cref{sec:verifycost}.
\Cref{tab:blocktimes} shows the block-verification times on all cores. On the Raspberry Pi 4, a block of either set takes about 8.5\,s, $1.84\times$ the worst-case Schnorr block, and each
signature costs about $1.8\times$ its bound $C_{\mathrm{eq}}$.
Even on the server with SHA-NI, both sets are about 8\% slower than the worst-case Schnorr block.
A fixed budget of 5\,s per block on the Raspberry Pi 4 allows $5\cdot7.96\cdot10^6/n$ compressions per signature,
which is $3{,}621$ for set A and $3{,}910$ for set B, still well below the cost at the mean target.

Raising the target brings both sets within the bound.
Since a signature costs $N(L-1)-T$ chain steps plus a fixed overhead, setting $C=C_{\mathrm{eq}}$ gives
$T=8{,}952$ for set A and $T=9{,}711$ for set B, against $6{,}138$ and $6{,}650$ at the mean.
We call these sets A+ and B+.
A full block of either then verifies on the Raspberry Pi~4 in the same 4.60\,s as a worst-case Schnorr block, and
on the server in 0.61\,s.
The cost moves to the signer: the expected number of nonce tries rises from $2{,}599$ to $120{,}130$ for set A, and
from $2{,}703$ to $181{,}864$ for set B (\Cref{tab:esp32ab}).
Because elliptic-curve arithmetic and SHA-256 slow down together on hardware without SHA instructions, $\rho$
varies far less across platforms than raw hashing speed does: 460 on the Raspberry Pi 4 and 585--606 on the
server with SHA-NI.

\subsection{ESP32-S3}\label{app:esp32}

On the ESP32-S3 the SHA-256 peripheral hashes a short message in $4.9$--$5.1\,\mu$s through the \texttt{esp-hal}
driver, against about $25\,\mu$s in software on the same processor.
Driving the peripheral directly through its registers, and reading back only the words needed for the truncated
output, lowered the cost of a chain step from about $5.8\,\mu$s to about $5.0\,\mu$s.
Every chain step fits in one 64-byte block.
The nonce digest of a 32-byte message takes two blocks, and its first block, which holds the salt, the message and
most of the address, is the same for every try; the register driver computes it once and restores the resulting
state (midstate), so each try costs one compression.

With the register driver, a chain step costs $5.4\,\mu$s for set A and $5.1\,\mu$s for set B, measured over key
generation, and a nonce try costs $8.1\,\mu$s for set A and $8.6\,\mu$s for set B, measured over all signing runs,
about one and a half chain steps: one compression, plus summing the digits of the digest in software.
The digest input is built once per signature, and each try rewrites only the nonce.

\Cref{tab:esp32ab} gives the results for the four sets.

\begin{table}[h]
\centering
\caption{Candidate sets on the ESP32-S3 with the register driver and a 3-byte nonce, 100 runs per set,
32-byte random messages.
Times are mean / median / 95th percentile where they vary; key generation, chain values and verification are
constant.}\label{tab:esp32ab}
\small
\setlength{\tabcolsep}{4pt}
\begin{tabular}{@{}lrrrr@{}}
\toprule
& A & A+ & B & B+ \\
\midrule
Signature & 198\,B & 198\,B & 227\,B & 227\,B \\
Target $T$ & 6{,}138 & 8{,}952 & 6{,}650 & 9{,}711 \\
Verification compressions & 6{,}143 & 3{,}329 & 6{,}655 & 3{,}594 \\
\midrule
Key generation & 65.8\,ms & 65.8\,ms & 68.1\,ms & 68.1\,ms \\
Verification & 33.7\,ms & 18.3\,ms & 35.0\,ms & 18.9\,ms \\
Signing, mean & 53\,ms & 1.11\,s & 57\,ms & 1.65\,s \\
\quad median & 48\,ms & 0.83\,s & 51\,ms & 1.14\,s \\
\quad 95th percentile & 83\,ms & 3.14\,s & 99\,ms & 4.71\,s \\
\quad of which chain values & 33\,ms & 48\,ms & 34\,ms & 50\,ms \\
Nonce tries, mean & 2{,}413 & 131{,}393 & 2{,}709 & 185{,}906 \\
\quad expected $1/p$ & 2{,}599 & 120{,}130 & 2{,}703 & 181{,}864 \\
\bottomrule
\end{tabular}
\end{table}

Verification time is the same in every run of a set, and halves from the mean target to the raised one, as the
count of compressions predicts.
Signing at the raised target is dominated by nonce grinding.
The expected signing time is $120{,}130\cdot8.1\,\mu\mathrm{s}+48\,\mathrm{ms}\approx1.02$\,s for A+ and
$181{,}864\cdot8.6\,\mu\mathrm{s}+50\,\mathrm{ms}\approx1.61$\,s for B+.
The measured means, 1.11\,s and 1.65\,s, agree within the sampling error of 100 runs, about 10\% of the mean, and
so do the mean numbers of tries.
The number of tries is geometrically distributed, so the 95th percentile is about three times the mean, as measured;
the slowest of the 100 runs took 5.3\,s for A+ and 10.0\,s for B+.

\subsection{Reference figures}

Kudinov and Nick~\cite{kudinovnick2025} report a Schnorr verification time of about $28\,\mu$s on a 4.5\,GHz Intel
Core i7, and a SHA-256 compression time of $0.168\,\mu$s for portable C and $0.135\,\mu$s when compiled for the
native processor, without SHA instructions.
From these they set a target of at most 2.6 compressions per byte of signature.
Their figures give $\rho\approx167$; our measurements on hardware without SHA instructions give $\rho=460$,
because that hardware is also slower at elliptic-curve arithmetic.

\end{document}